\documentclass{article}
\newif\ifmainfile
\mainfiletrue
\usepackage{xspace}
\usepackage{paralist}

\usepackage{amsmath}
\usepackage{amssymb}
\usepackage{amsthm}
\usepackage{mathtools}

\usepackage[hidelinks]{hyperref}
\usepackage[nameinlink]{cleveref}

\usepackage{libertine}
\usepackage[libertine,vvarbb]{newtxmath}
\usepackage[scr=rsfso]{mathalfa}
\usepackage{utfsym}

\usepackage{booktabs}
\usepackage{xcolor}
\usepackage[most,breakable]{tcolorbox}
\usepackage{tikz}
\usetikzlibrary{positioning,arrows.meta,fit,backgrounds,calc}

\usepackage{algorithm}
\usepackage{algpseudocode}

\newtheorem{lemma}{Lemma}
\theoremstyle{definition}
\newtheorem{example}{Example}
\newtheorem{assumption}{Assumption}

\crefname{equation}{}{}
\crefname{assumption}{Assumption}{Assumptions}
\crefname{theorem}{Theorem}{Theorems}
\crefname{lemma}{Lemma}{Lemmas}
\crefname{proposition}{Proposition}{Propositions}
\crefname{corollary}{Corollary}{Corollaries}
\crefname{algorithm}{Algorithm}{Algorithms}
\crefname{figure}{Figure}{Figures}
\crefname{example}{Example}{Examples}
\crefname{section}{Section}{Sections}

\expandafter\def\csname ver@algorithmic.sty\endcsname{}
\ifmainfile
    \usepackage[preprint]{icml2026}
\else
    \usepackage{times}
\fi

\usepackage{balance}

\usepackage{tikz}
\usepackage{pgfplots}
\pgfplotsset{compat=newest}
\usepgfplotslibrary{groupplots}
\usepackage{hf-tikz}
\usetikzlibrary{tikzmark}
\usetikzlibrary{calc}
\usepackage{etoolbox}
\errorcontextlines\maxdimen
\usepackage{pgfplotstable}
\usetikzlibrary{intersections}
\usepgfplotslibrary{fillbetween}
\usetikzlibrary{patterns.meta}

\definecolor{red1}{HTML}{E3120B} 
\definecolor{red2}{HTML}{CC100A} 
\definecolor{red3}{HTML}{F6423C} 
\definecolor{red4}{HTML}{FEE7E7} 

\definecolor{backgroundred1}{HTML}{E1D0D0} 
\definecolor{backgroundred2}{HTML}{EBE0E0} 
\definecolor{backgroundred3}{HTML}{F5F0EF} 

\definecolor{blue1}{HTML}{141F52} 
\definecolor{blue2}{HTML}{1F2E7A} 
\definecolor{blue3}{HTML}{2E45B8} 
\definecolor{blue4}{HTML}{475ED1} 
\definecolor{blue5}{HTML}{D6DBF5} 
\definecolor{blue6}{HTML}{EBEDFA} 

\definecolor{backgroundblue1}{HTML}{D0D3E1} 
\definecolor{backgroundblue2}{HTML}{E0E2EB} 
\definecolor{backgroundblue3}{HTML}{EFF0F5} 

\definecolor{green1}{HTML}{4C9C16} 
\definecolor{green2}{HTML}{62C91D} 
\definecolor{green3}{HTML}{7BE236} 
\definecolor{green4}{HTML}{E2F9D2} 
\definecolor{green5}{HTML}{F0FCE9} 

\definecolor{yellow1}{HTML}{F9C31F} 
\definecolor{yellow2}{HTML}{FBD051} 
\definecolor{yellow3}{HTML}{FCDE83} 
\definecolor{yellow4}{HTML}{FEF2CD} 
\definecolor{yellow5}{HTML}{FEF8E6} 

\definecolor{orange1}{HTML}{F97A1F} 
\definecolor{orange2}{HTML}{FB9851} 
\definecolor{orange3}{HTML}{FCB583} 
\definecolor{orange4}{HTML}{FEE1CD} 
\definecolor{orange5}{HTML}{FEF0E6} 

\definecolor{gray1}{HTML}{0D0D0D} 
\definecolor{gray2}{HTML}{1A1A1A} 
\definecolor{gray3}{HTML}{333333} 
\definecolor{gray4}{HTML}{595959} 
\definecolor{gray5}{HTML}{666666} 
\definecolor{gray6}{HTML}{B3B3B3} 
\definecolor{gray7}{HTML}{D9D9D9} 
\definecolor{gray8}{HTML}{F2F2F2} 
\definecolor{gray9}{HTML}{FFFFFF} 

\colorlet{minty_color}{blue2}          
\colorlet{minty_color_tail_5}{orange2}
\colorlet{minty_color_tail_95}{blue2}
\colorlet{stored_color}{red1}          
\colorlet{stored_point_color}{gray1}   
\colorlet{infeasible_color}{gray6}     
\colorlet{error_low_color}{backgroundblue3}  
\colorlet{error_mid1_color}{blue5}
\colorlet{error_mid2_color}{blue4}
\colorlet{error_high_color}{blue1}           

\pgfplotsset{minty/.style={solid,mark=square*,mark options={solid},mark size=1.2pt,minty_color}}
\pgfplotsset{stored/.style={solid,mark=*,mark options={solid},mark size=1.2pt,stored_color}}
\pgfplotsset{stored_band/.style={draw=none,fill=stored_color,fill opacity=0.2}}
 
\pgfplotsset{stored_points/.style={only marks,mark=*,mark size=1pt,stored_point_color}}
\pgfplotsset{colormap={error_input}{
    color=(error_low_color) color=(error_mid1_color) color=(error_mid2_color) color=(error_high_color)}}

\colorlet{exact_color}{red2}          
\colorlet{collision_color}{orange1}    
\colorlet{reference_color}{gray4}      
\colorlet{obstacle_color}{gray6}       
 
\pgfplotsset{minty_line/.style={solid,minty_color}}                                  
\pgfplotsset{minty_tail/.style={very thick, dash pattern=on 4pt off 2pt on 1pt off 2pt,minty_color_tail_95}}    
\pgfplotsset{minty_tail_5/.style={very thick, dash pattern=on 4pt off 2pt on 1pt off 2pt,minty_color_tail_95}}    
\tikzset{exact_ref/.style={very thick,dash pattern=on 3pt off 3pt,exact_color}}           
\tikzset{exact_ref_tail/.style={very thick,dash pattern=on 1pt off 1.5pt,exact_color}}
\tikzset{zero_clearance/.style={thick,black}}
 
\pgfplotsset{traj_exact/.style={thin,exact_color,opacity=0.35,forget plot}}
\pgfplotsset{traj_exact_black/.style={thin,black,opacity=0.35,forget plot}}       
\pgfplotsset{traj_minty/.style={thin,minty_color,opacity=0.35,forget plot}}
\pgfplotsset{traj_collision/.style={semithick,collision_color,opacity=0.8,forget plot}}
\pgfplotsset{nominal_halo/.style={line width=1.6pt,white,forget plot}}
\pgfplotsset{nominal/.style={semithick,dash pattern=on 3pt off 2pt,reference_color,forget plot}}
\tikzset{obstacle/.style={fill=obstacle_color,draw=none}}
\tikzset{obstacle_margin/.style={very thin,dash pattern=on 0.5pt off 1pt,obstacle_color}}

\colorlet{moreau_color}{reference_color}     
\colorlet{moreau_warm_color}{orange1}        
\definecolor{rank_ramp1}{HTML}{104281}       
\definecolor{rank_ramp2}{HTML}{1C5CAB}
\definecolor{rank_ramp3}{HTML}{2A78D6}
\pgfplotsset{method_bar/.style={ybar,bar width=0.8,bar shift=0pt,draw=none,forget plot}}
\tikzset{hatch_none/.style={}}
\tikzset{hatch_galerkin/.style={postaction={pattern={Lines[angle=-45,distance=2.2pt,line width=0.5pt]},pattern color=white}}}      
\tikzset{hatch_compression/.style={postaction={pattern={Lines[angle=45,distance=2.2pt,line width=0.5pt]},pattern color=white}}}    
\pgfplotsset{step_range/.style={draw=none,mark=none,forget plot,error bars/y dir=both,error bars/y explicit,
    error bars/error bar style={black,line width=0.6pt},error bars/error mark options={black,line width=0.6pt,mark size=1.5pt,rotate=90}}}
\pgfplotsset{batched/.style={only marks,mark=o,mark size=1.6pt,mark options={line width=0.8pt},forget plot}}
\pgfplotsset{du_tail/.style={only marks,mark=-,mark size=3pt,mark options={line width=1.2pt},black,forget plot}}

\colorlet{nn_color}{orange1}          
\colorlet{taylor_color}{green1}       
\pgfplotsset{nn/.style={solid,mark=triangle*,mark options={solid},mark size=1.6pt,nn_color}}
\pgfplotsset{nn_band/.style={draw=none,fill=nn_color,fill opacity=0.2,forget plot}}
\tikzset{taylor_ref/.style={very thick,dash pattern=on 3pt off 3pt,taylor_color}}

\pgfplotsset{
    axis line style = {color=gray1,semithick},
    tick style = {color=gray1,semithick},
    tick label style = {color=gray1},
    every axis label/.append style = {color=gray1,font=\footnotesize},
    every axis plot/.append style={thick},
    legend style = {
        draw=gray1,
        style={text=gray1},
        semithick,
        font=\footnotesize
    },
    grid style = {gray7},
    tick label style={font=\scriptsize},
    grid=both,
    legend cell align=left,
    title style = {font=\footnotesize},
    colorbar style={
        tick label style={font=\scriptsize},
        label style={font=\footnotesize},
    }
}
\newcommand{\N}{\mathbb{N}}

\newcommand{\R}{\mathbb{R}}

\newcommand{\A}{A(\theta)}
\newcommand{\G}{G(\theta)}
\renewcommand{\P}{P(\theta)}
\newcommand{\h}{h(\theta)}
\renewcommand{\b}{b(\theta)}
\newcommand{\q}{q(\theta)}
\newcommand{\x}{x(\theta)}
\renewcommand{\l}{\lambda(\theta)}

\newcommand{\m}{\mu(\theta)}

\newcommand{\nn}{n_\text{in}}
\newcommand{\nq}{n_\text{eq}}

\newcommand{\chg}[1]{{\color{red1}#1}}

\newcommand{\numactivesets}[1]{%
  \pgfplotstableread{#1}\activesettable
  \gdef\activesetmax{-1}%
  \def\activesetnan{nan}%
  \pgfplotstableforeachcolumnelement{active_set}\of\activesettable\as\activesetcell{%
    \ifx\activesetcell\activesetnan\else
      \pgfmathtruncatemacro\activesetnew{max(\activesetmax, \activesetcell)}%
      \global\let\activesetmax\activesetnew
    \fi}%
  \pgfmathtruncatemacro\activesetcount{\activesetmax + 1}%
  \activesetcount}

\icmltitlerunning{Taylor-Made MPC: Sample-Efficient Solution Maps for Parametric QPs}

\begin{document}

\twocolumn[
  \icmltitle{Taylor-Made MPC: Sample-Efficient Solution Maps for Parametric QPs}
  \begin{icmlauthorlist}
    \icmlauthor{Riccardo Zuliani}{yyy}
    \icmlauthor{Beh\c{c}et A\c{c}{\i}kme\c{s}e}{zzz}
  \end{icmlauthorlist}
  \icmlaffiliation{yyy}{Automatic Control Laboratory, ETH Z\"urich}
  \icmlaffiliation{zzz}{University of California at Berkeley}
  \icmlcorrespondingauthor{Riccardo Zuliani}{rzuliani@ethz.ch}
  \icmlkeywords{Model Predictive Control, Explicit MPC, Model Order Reduction}
  \vskip 0.3in
]

\printAffiliationsAndNotice{
    The work of Riccardo Zuliani is supported by the Swiss National Science Foundation %
    under NCCR Automation (grant agreement 51NF40\_180545).
}

\begin{abstract}
Model predictive control requires solving an optimization problem at every sampling instant, which can be prohibitive for fast or embedded systems.
We propose a learning-based approximate MPC scheme that only involves basic mathematical operations and is GPU friendly. 
It applies to general quadratic programs where the parameter can enter any problem element, enabling nonlinear MPC through the real-time iteration.
Two models, one for the primal and one for the dual variables, are built using trajectory piecewise linearization. 
Each training point contributes a full local model of the solution map, which makes the scheme highly sample efficient.
New points are added on the fly without retraining, refining accuracy where the system operates, and compression further reduces computational cost.
We demonstrate the advantages of our scheme over classic explicit MPC and neural-network alternative on linear and nonlinear control examples.
\end{abstract}

\section{Introduction}\label{section:introduction}
Model Predictive Control (MPC) is an optimization-based control technique with a long-standing history of success both in industry and academia \cite{Garca1989}.
At its core, MPC consists of a sequence of linear or nonlinear optimization problems, one for each sampling instant, where a future prediction of the state-input trajectories of a dynamical system, starting at the current system state, is optimized to minimize a given cost while fulfilling constraints.
Many numerical tools have been developed over the years to solve such problems \cite{Ferreau2014,Wachter2005,Verschueren2021}.

After the recent surge of interest in GPU computing and parallelization, several authors have proposed quadratic programming solvers capable of solving several thousands of problems in parallel on a GPU \cite{moreau2026,song2026cupiqp,Adabag2026}.
However, these methods still cannot match the speed of CPU-based solvers on single problem instances.

A concurrent and highly relevant direction of research is \emph{explicit MPC}: this term refers to methods that attempt to reconstruct in full or in part the exact solution map of the MPC problem, which is a piecewise affine function for linear-quadratic MPC problems \cite{Bemporad2002}.
These methods, however, are generally limited to linear MPCs, and suffer from the curse of dimensionality: the number of critical regions grows combinatorially with the problem size, rendering the method impractical for large dimensions.
Neural-network approximations \cite{Hertneck2018,Karg2020,Chen2022} can overcome the curse of dimensionality, but generally require a large dataset for training.

In this paper, we propose a novel approach to approximate the solution map of a parametric quadratic program, such as those arising in MPC.
Our method collects a dataset of exact solutions to form a reduced-order model which can then be evaluated at a fraction of the cost required to solve the problem in full, only requiring simple mathematical operations like matrix multiplication or the ReLU.
The resulting approximation can be easily parallelized on a GPU and is significantly faster than CPU-based solvers on single problem instances.
The parameter $\theta$ is not limited to the right-hand side of the constraints, as in most of the existing explicit MPC schemes, and it is allowed to enter any QP element.
This allows us to deploy our approximation on nonlinear MPC problems through the real-time iteration \cite{Diehl2005}, which consists of linearizing the nonlinear system dynamics, cost, and constraints, along the previous MPC prediction.

The approximate model is built upon the Trajectory Piecewise Linearization (TPWL) method of \cite{Rewienski2003}, which consists of blending multiple Taylor expansions, weighting each based on the distance between their expansion point and the test point.
Since each training point provides a full local linear model of the solution map, our method is more sample efficient than a neural-network-based alternative.
Moreover, new training parameters (each requiring an exact QP solution) can be added to the training set \emph{on the fly}, that is, only if the existing approximation is too coarse for such parameters, without having to retrain.
Thanks to this adaptive data collection, our scheme refines its accuracy around the operating conditions it encounters, rather than over the entire parameter space, and extends automatically to new regions as they are visited.
We develop two separate approximate models: one for the Lagrange multiplier $\lambda$ of the inequality constraints, and one for the primal variable $x$, ensuring that $\lambda$ remains non-negative.
This technique is inspired by \cite{Valmorbida2023}, which leverages ramp functions to construct explicit solutions of multi-parametric QPs.
After building the approximation, we can additionally compress the output and the input dimension of each Taylor model to further reduce evaluation cost and memory footprint.
For the input, we compress the differences $\theta - \theta_i$ rather than $\theta$ itself, discarding directions common to all training points.

Our contributions are as follows:
\begin{compactenum}
    \item a TPWL-based approximation of the solution map of a parametric QP where the parameter can enter any QP element (i.e., cost and constraint matrices, and not only the right-hand side of the constraints);
    \item a structured decomposition of the solution map with separate approximate models for the inequality multipliers $\lambda$ and the primal variable $x$, inspired by \cite{Valmorbida2023};
    \item an adaptive data-collection scheme that can add training points on the fly if the approximation is too coarse without having to retrain;
    \item a two-level compression scheme that projects each Taylor model onto low-dimensional output and input subspaces, reducing memory and evaluation cost;
    \item an open-source JAX implementation of the approximation scheme that only uses elementary operations and can be run on GPU, available on \href{https://github.com/RiccardoZuliani98/tmqp/tree/main}{Github}.
\end{compactenum}

While increasing the number of points in the training dataset reduces the approximation error, our scheme does not guarantee constraint satisfaction or closed-loop stability, which is left for future research.

\paragraph*{Related work}

\textit{Explicit MPC.}
The idea of solving MPC problems without relying on online optimization started with \citet{Bemporad2002}, where the authors computed the exact piecewise affine solution map of a linear-quadratic MPC offline, and deployed the controller online with a lookup table.
The approach has been extended to nonlinear systems \cite{Johansen2004} and to general convex programming problems \cite{Bemporad2006}, but scales poorly with the problem size; additionally, \citet{Bemporad2006} require joint convexity in the primal variable and the parameter, ruling out, e.g., parameters entering the left-hand side of the constraints.
Ramp-function reformulations of the KKT conditions \cite{Valmorbida2023} yield exact neural-network representations of linear MPC \cite{Drummong2024,Koeln2026}, but only when the parameter enters the right-hand side of the constraints. Our projection $\lambda = [u]_+$ plays the role of the ramp function, but within an approximation that allows the parameter to enter any QP element.

\textit{Learning-based approximations.}
Neural networks have been used to approximate the solution map of linear and nonlinear MPCs \cite{Parisini1995,Cavagnari1999,Akesson2006}, alongside specialized regressors such as sparse-grid interpolation \cite{Chakrabarty2017}, time-delay networks combined with regression trees \cite{Drgona2018}, and deep networks trained on the closed-loop cost \cite{Cao2020}.
Guarantees can be obtained by projecting onto a control invariant set \cite{Chen2018}, certifying stability and constraint satisfaction via mixed-integer programs \cite{Karg2020b,Fabiani2023}, or bounding the suboptimality with a dual network \cite{Zhang2021}, mostly for linear systems.
Since each sample only provides the solution at a single parameter, these methods typically need large datasets; our method instead stores a full local model of the solution map at every sample.
Recently, \citet{Luken2023} addressed this issue by including the sensitivities of the nonlinear MPC solution map in the training loss. 
However, the network still has to fit a single global model, which requires many samples in high dimensions, and it must be retrained whenever new data are added.

\textit{Model order reduction in MPC.}
Another line of work reduces the prediction model, e.g., via balanced truncation before computing an explicit law \cite{Hovland2008}, or via proper orthogonal decomposition and Galerkin projection, possibly combined with TPWL or local linearizations \cite{Xie2011,Tonkens2021}.
Stability and robustness guarantees have been derived by bounding the reduction error \cite{Lohning2014,Lorenzetti2022,Alora2023}.
However, several of these methods are restricted to linear systems \cite{Hovland2008,Lohning2014,Lorenzetti2022}, or reduce a nonlinear process to a linear model controlled by linear MPC \cite{Xie2011}.
Moreover, they compress the \emph{model} and still solve an optimization problem online; we instead compress the \emph{solution map} and do not require online optimization.

\paragraph*{Notation}
Let $r\in\R^n$.
We define $\|r\|_\Gamma := (r^\top \Gamma r)^{1/2}$, and use $[r]_+$ to denote the projection on the non-negative orthant.
Given a convex cone $\mathcal{K} \subset \R^n$, we use $\mathcal{K}^\circ$ to denote its polar.
We use $\Pi_\mathcal{K}: \R^n\to \mathcal{K}$ to denote the orthogonal projector onto the convex set $\mathcal{K}$.

\section{Problem Formulation} \label{section:problem_formulation}
Consider the following parametric quadratic program
\begin{subequations}
\label{eq:qp}\begin{align}
\operatorname*{minimize}_x & \quad \frac{1}{2}x^\top \P x + \q^\top x \\
\text{subject to} & \quad \A x = \b, \label{eq:qp:eq} \\
& \quad \G x \leq \h, \label{eq:qp:ineq}
\end{align}
\end{subequations}
where $x\in\R^{n_x}$, $\theta\in\R^{n_\theta}$ is a parameter, and $\nq$ and $\nn$ denote the number of rows in \cref{eq:qp:eq} and \cref{eq:qp:ineq}, respectively.
We use $(\x,\l,\m)$ to denote any solution of \cref{eq:qp}.

Problem formulations like \cref{eq:qp} arise frequently, especially in the context of MPC, as we show in \cref{example:linear_mpc,example:rti}.
Our goal is to obtain an approximate solution of \cref{eq:qp} efficiently and only using basic mathematical operations, such as matrix-vector products, matrix-matrix products, or elementary componentwise operations (such as the ReLU, or the exponential function).
Our approximation is constructed using a data-set $\mathcal{D}$ consisting of solutions of \cref{eq:qp} at different values of $\theta$ as well as their sensitivities (which can be computed using the technique outlined in \cref{section:problem_formulation:sensitivity}).

To ensure well-posedness of the problem and existence of the sensitivity, we impose the following assumption.

\begin{assumption}\label{ass:standing}
For every $\theta$ in the training set, the quadratic program in \cref{eq:qp} is strongly convex (i.e., $P(\theta) \succ 0$) and satisfies the linear independence constraint qualification (LICQ) and strict complementarity slackness (SCS).
Moreover, the QP ingredients are smooth in $\theta$.
\end{assumption}

Strong convexity guarantees that the primal solution $x(\theta)$ of \cref{eq:qp} is unique, allowing us to construct a well defined approximation map.
This assumption could be relaxed to the \emph{second-order sufficient conditions of optimality}.
The LICQ is satisfied at $x(\theta)$ if the rows of $A(\theta)$ and $G_\mathcal{I}(\theta)$ are linearly independent, where $\mathcal{I} \subset [1,n_\text{in}]$ is the set of indices $i$ corresponding to active inequality constraints, that is, $\mathcal{I}=\{ i \in [1,n_\text{in}]: G_i(\theta) x(\theta) = h_i(\theta) \}$.
If LICQ is not satisfied, our method could still be used by adding regularization to the KKT system, for example using the technique of \cite{Zuliani2025}.
SCS holds at $(x(\theta),\lambda(\theta))$ whenever the problem does not have weakly active constraints, i.e., if $G_i(\theta)x(\theta)=h_i(\theta)$ implies $\lambda_i(\theta)>0$.
This constraint qualification ensures that for small perturbations of $\theta$ the active set $\mathcal{I}$ of \cref{eq:qp} does not change, and it holds almost for almost every $\theta$.
Throughout the rest of the paper we assume that \cref{ass:standing} holds true.

\begin{example}[Linear MPC]\label{example:linear_mpc}
\begin{subequations}\label{eq:mpc}
Consider the linear time-invariant system
\begin{align}\label{eq:lti_dynamics}
x_{t+1}=Ax_t+Bu_t,
\end{align}
whose state $x_t$ and input $u_t$ must satisfy the constraints
\begin{align}\label{eq:polytopic_constraints}
G_x x_t \leq h_x, ~~ G_u u_t \leq h_u,~~ \forall t\in\N.
\end{align}
The goal is to steer the state to a setpoint $x_\text{ref}$ by choosing the input at each time-step $t$ while minimizing the cost
\begin{align}
\ell(x_t,u_t)=\|x_t-x_\text{ref}\|_Q^2 + \|u_t-u_\text{ref}\|_R^2,
\end{align}
where $Q \succeq 0$, $R \succ 0$, and $u_\text{ref}$ satisfies $x_\text{ref}=Ax_\text{ref}+Bu_\text{ref}$.

One way to solve the problem is with a \emph{linear-quadratic MPC}, where at each time-step $t$ the input $u_t$ is given by the $u_{0|t}$ entry of the optimizer of the quadratic program
\begin{align}\label{eq:linear_mpc}
\begin{split}
\operatorname*{minimize}_{x_{\cdot|t},u_{\cdot|t}} & \quad \sum_{k=0}^{N-1} \ell(x_{k|t},u_{k|t}) + \|x_{N|t}-x_\text{ref}\|_S^2,\\
\text{subject to} & \quad x_{k+1|t}=Ax_{k|t}+Bu_{k|t}, ~ k \in [0,N-1], \\
& \quad G_x x_{k|t} \leq h_x,~ k \in [0,N], \\
& \quad G_u u_{k|t} \leq h_u,~ k \in [0,N-1], \\
& \quad x_{0|t} = x_t,
\end{split}
\end{align}
where $N\in\N$ is a finite prediction horizon, and the subscript $k|t$ denotes the $k$-step ahead prediction made at time $t$.
The matrix $S \succ 0$ is given by the solution of the discrete-time Algebraic Riccati equation associated to $A$, $B$, $Q$, $R$, which exists whenever $(A,B)$ is stabilizable and $(Q^{1/2},A)$ is detectable.

Problem \cref{eq:linear_mpc} is an instance of \cref{eq:qp} with decision variable $x=(x_{0|t},\dots,x_{N|t},u_{0|t},\dots,u_{N-1|t})$ and parameter $\theta=(x_t,x_\text{ref},u_\text{ref})$, where $P$, $A$, $G$, and $h$ are constant, and $q$ and $b$ depend affinely on $\theta$ (see \cref{section:app:linear_mpc} for the exact expressions).
\end{subequations}
\end{example}

Our approach can be used with nonlinear MPC if one uses previous predictions to linearize the nonlinear constraints.

\begin{example}[Nonlinear MPC using RTI]\label{example:rti}
\begin{subequations}
Suppose the dynamics of the system in \cref{eq:lti_dynamics} become $x_{t+1}=f(x_t,u_t)$, and that the polytopic constraints in \cref{eq:polytopic_constraints} become $g(x_t,u_t) \leq 0$, where both $f$ and $g$ are nonlinear twice continuously differentiable functions, and $u_\text{ref}$ satisfies $x_\text{ref}=f(x_\text{ref},u_\text{ref})$.
The MPC problem \cref{eq:linear_mpc} becomes a general nonlinear programming problem (NLP)
\begin{align}\label{eq:nonlinear_mpc}
\begin{split}
\operatorname*{minimize}_{x_{\cdot|t},u_{\cdot|t}} & \quad \sum_{k=0}^{N-1} \ell(x_{k|t},u_{k|t}) + \|x_{N|t}-x_\text{ref}\|_S^2\\
\text{subject to} & \quad x_{k+1|t}=f(x_{k|t},u_{k|t}), ~ k \in [0,N-1], \\
& \quad g(x_{k|t},u_{k|t}) \leq 0, ~ k \in [0,N-1], \\
& \quad x_{0|t} = x_t.
\end{split}
\end{align}
A common technique used in practice, the \textit{real-time iteration} \cite{Diehl2005}, consists of linearizing the nonlinear constraints in \cref{eq:nonlinear_mpc} along the shifted state-input trajectory of the previous time step $\{(x_{k|t-1}, u_{k|t-1})\}_{k\in[1,N]}$, where $u_{N|t-1}$ can, for example, be chosen equal to $u_{N-1|t-1}$.
This eliminates most of the computational complexity of the problem, reducing the NLP to a single QP.
The dynamics are approximated by
\begin{align}
x_{k+1|t} = A_{k|t} x_{k|t} + B_{k|t} u_{k|t} + c_{k|t},~~ k \in [0,N-1],
\end{align}
where $x_{0|t}=x_t$ and $A_{k|t} = \partial_x f(x_{k+1|t-1},u_{k+1|t-1})$, $B_{k|t} = \partial_u f(x_{k+1|t-1},u_{k+1|t-1})$, and $c_{k|t} = f(x_{k+1|t-1},u_{k+1|t-1}) - A_{k|t}x_{k+1|t-1} - B_{k|t}u_{k+1|t-1}$.
Similarly, the nonlinear constraints can be approximated for each $k$ with $G^x_{k|t} x_{k|t} + G^u_{k|t} u_{k|t} \leq h_{k|t}$, where $G^x_{k|t}$ and $G^u_{k|t}$ are the Jacobians of $g$ with respect to $x$ and $u$ at $(x_{k+1|t-1},u_{k+1|t-1})$, and $h_{k|t} = G^x_{k|t}x_{k+1|t-1} + G^u_{k|t}u_{k+1|t-1} - g(x_{k+1|t-1},u_{k+1|t-1})$.
The resulting QP is given by 
\begin{align}\label{eq:nonlinear_mpc_rti}
\begin{split}
\operatorname*{minimize}_{x_{\cdot|t},u_{\cdot|t}} & \quad \sum_{k=0}^{N-1} \ell(x_{k|t},u_{k|t}) + \|x_{N|t}-x_\text{ref}\|_S^2\\
\text{subject to} & \quad x_{k+1|t}=A_{k|t}x_{k|t}+B_{k|t}u_{k|t}+c_{k|t}, \\
& \quad G^x_{k|t} x_{k|t} + G^u_{k|t} u_{k|t} \leq h_{k|t}, \\
& \quad x_{0|t} = x_t,~ k \in [0,N-1],
\end{split}
\end{align}
where $\theta = (x_t, x_\text{ref}, u_\text{ref}, \{x_{k|t-1},u_{k|t-1}\}_{k\in[1,N]})$.
Observe that \cref{eq:linear_mpc} and \cref{eq:nonlinear_mpc_rti} share the same $P$ and $q$; however here $A$, $G$, and $h$ depend on $\theta$ (see \cref{section:app:nonlinear_mpc} for the exact expression).
\end{subequations}
\end{example}

\section{Optimality and Sensitivity Analysis}\label{section:preliminaries}
Our approximation technique is based on well established results on optimality and sensitivity of solution maps, which we report here for completeness.

\subsection{KKT conditions}

Under \cref{ass:standing}, the following KKT conditions are necessary and sufficient for the optimality of the primal-dual pair $(x,\lambda,\mu)$:
\begin{subequations}\label{eq:kkt}
\begin{align}
\P x + \q + \G^\top \lambda + \A^\top \mu & = 0, \label{eq:kkt:stationarity} \\
\A x - \b & = 0, \label{eq:kkt:eq} \\
w:= \G x - \h & \leq 0, \label{eq:kkt:ineq} \\
\lambda \geq 0,~ \lambda \circ w & = 0 \label{eq:kkt:complementarity},
\end{align}
\end{subequations}
where we used $w$ to denote the slack $\G x-\h$.

The primal feasibility and complementarity conditions \cref{eq:kkt:ineq,eq:kkt:complementarity} can be expressed by a single condition using Moreau's decomposition.
\begin{lemma}[Moreau Decomposition]\label{lemma:moreau}
Let $\mathcal{K} \subset \R^n$ be a closed convex cone.
Then the following statements are equivalent:
\begin{compactenum}[(i)]
    \item $v \in \mathcal{K}$, $w \in \mathcal{K}^\circ$, $v \perp w$;
    \item $v=\Pi_{\mathcal{K}}[u]$, $w=\Pi_{\mathcal{K}^\circ}[u]$, $u=v+w$.
\end{compactenum}
\end{lemma}
In essence, \cref{lemma:moreau} shows that any pair of orthogonal vectors $v$ and $w$ that belong to cones that are polar to each other are precisely the projections of a third vector $u$ onto the two cones, and additionally $u=v+w$.
In \cref{eq:kkt:ineq,eq:kkt:complementarity}, $\lambda$ belongs to the non-negative orthant $\R_{\geq 0}^{n_\text{in}}$ and the slack $w$ belongs to its polar $\R_{\leq 0}^{n_\text{in}}$.
Therefore, by \cref{lemma:moreau}, \cref{eq:kkt:ineq,eq:kkt:complementarity} are equivalent to
\begin{align}
u=\lambda+w,~~ \lambda=[u]_+,~~ w=Gx-h=-[-u]_+.
\end{align}
Because of the complementarity condition, the primal-dual solution map of \cref{eq:qp} is, in general, only piecewise smooth in $\theta$.
It is smooth on each region where the active set $\mathcal{I}$ is constant, and may lose differentiability at the boundaries between these regions, where some constraint switches between active and inactive (i.e., where some component of $u$ changes sign).

\subsection{Solution Sensitivity}\label{section:problem_formulation:sensitivity}

Under \cref{ass:standing}, the map $\theta\mapsto(\x,\l,\m)$ is smooth in a neighborhood of each training point, and its derivative $(dx,d\lambda,d\mu)$ at $\theta$ can be obtained by solving the set of linear systems of equations
\begin{subequations}
\label{eq:sensitivity}\begin{align}
\begin{bmatrix} P(\theta) & G_\mathcal{I}(\theta)^\top & A(\theta)^\top \\ A(\theta) & 0 & 0 \\ G_\mathcal{I}(\theta) & 0 & 0 \end{bmatrix}
\begin{bmatrix} dx \\ d\lambda_\mathcal{I} \\ d\mu \end{bmatrix} & = - n(\theta,x,\lambda,\mu),\\
d \lambda_{i} & = 0,~~ \forall i \in \bar{\mathcal{I}},
\end{align}
where $\bar{\mathcal{I}} = [1,n_\text{in}] \setminus \mathcal{I}$, the primal-dual variables are all evaluated at $\theta$, and
\begin{align}
n(\theta,x,\lambda,\mu) = \begin{bmatrix} dPx + dq + dG_\mathcal{I}^\top \lambda_\mathcal{I} + dA^\top \mu \\ dAx - db \\ dG_\mathcal{I}x - dh_\mathcal{I} \end{bmatrix},
\end{align}
\end{subequations}
with all elements evaluated at $\theta$.
This result follows from the implicit function theorem applied to \cref{eq:kkt:stationarity,eq:kkt:eq} and to the complementarity condition \cref{eq:kkt:complementarity}.
Note that under \cref{ass:standing}, the matrix on the left hand-side is invertible.

\section{Proposed Method}\label{section:proposed_method}
As discussed in \cref{lemma:moreau}, the solution map of \cref{eq:qp} is piecewise smooth in $\theta$ due to changes in the active set $\mathcal{I}$.
Our method is built on the observation that the nonsmoothness can be confied to $\lambda$.
Upon fixing $\lambda$, $x$ and $\mu$ become smooth functions of $\theta$ and $\lambda$.
Our approximation consists of three steps: (i) approximate the vector $u(\theta)$ appearing in the Moreau decomposition, (ii) recover $\lambda(\theta)=[u(\theta)]_+$ through a projection, and (iii) approximate $x(\theta)$ by treating it as a function of $\theta$ and $\lambda$.

\subsection{Structure of the Solution Map}

If the optimal inequality multiplier $\lambda(\theta)$ is known, the KKT conditions \cref{eq:kkt:stationarity,eq:kkt:eq} uniquely determine $x(\theta)$ and $\mu(\theta)$ as the solution of
\begin{subequations}
\label{eq:kkt:reduced}\begin{align}
P(\theta)x+A(\theta)^\top \mu & = - q(\theta) - G(\theta)^\top\lambda =: -\tilde{q}(\theta,\lambda), \\
A(\theta)x & = b(\theta),
\end{align}
\end{subequations}
which we write compactly as $K(\theta)\left[\begin{smallmatrix}x\\\mu\end{smallmatrix}\right]=m(\theta,\lambda)$, where
\begin{align}\label{eq:kkt:reduced_system}
K(\theta) = \begin{bmatrix} P(\theta) & A(\theta)^\top \\ A(\theta) & 0 \end{bmatrix},~~ m(\theta,\lambda) = \begin{bmatrix} -\tilde{q}(\theta,\lambda) \\ b(\theta) \end{bmatrix},
\end{align}
Under \cref{ass:standing}, $K(\theta)$ is invertible. 
The conditions in \cref{eq:kkt:reduced} effectively reduce the inequality-constrained QP \cref{eq:qp} to the equality-constrained QP parameterized by $\theta$ and $\lambda$
\begin{subequations}
\label{eq:qp:equality}\begin{align}
\operatorname*{minimize}_x & \quad \frac{1}{2} x^\top P(\theta)x + \tilde{q}(\theta,\lambda)^\top x \\
\text{subject to} & \quad A(\theta)x=b(\theta).
\end{align}
\end{subequations}
Since \cref{eq:qp:equality} has no inequality constraints, its active set is constant and therefore its solution map is continuously differentiable in $\theta$ and $\lambda$.

Combining \cref{eq:kkt:reduced} with \cref{lemma:moreau}, the exact solution of \cref{eq:qp} is characterized by the fixed-point relation
\begin{subequations}
\label{eq:solution_structure}\begin{align}
\begin{bmatrix} x(\theta) \\ \mu(\theta) \end{bmatrix} & = K(\theta)^{-1} m(\theta,\lambda(\theta)), \label{eq:solution_structure:xmu} \\
\l & = [u(\theta)]_+, \label{eq:solution_structure:lambda} \\
u(\theta) & =\l+\G\x-\h. \label{eq:solution_structure:u}
\end{align}
\end{subequations}
Our approximation mirrors this structure: we use TPWL to construct two separate approximations of \cref{eq:solution_structure:xmu} and \cref{eq:solution_structure:u}, while keeping the projection $[\cdot]_+$ in \cref{eq:solution_structure:lambda} exact.
Unlike $\lambda$, the vector $u$ retains the slack of inactive constraints, and therefore each model also encodes how far every constraint is from becoming active.

\subsection{Solution Map Approximation}\label{section:approx}

Let $\{ \theta_i \}_{i\in[1,M]}$ be a set of training points.
For each $\theta_i$, we solve \cref{eq:qp} to obtain the primal-dual solution $x_i,\lambda_i,\mu_i$, and compute its sensitivity $dx_i,d\lambda_i,d\mu_i$ through \cref{eq:sensitivity}.
Our approximation is then constructed as
\begin{subequations}
\label{eq:approximation}
\begin{align}
\hat u(\theta) & = \sum_{i=1}^{M} \alpha_i(\theta) \left[ u_i + du_i (\theta-\theta_i) \right], \label{eq:u_expansion} \\
\hat{\lambda}(\theta) & = [\hat{u}(\theta)]_+, \label{eq:lambda_approx} \\
\hat x(\theta) & = \sum_{i=1}^{M} \alpha_i(\theta) \big[ x_i + \partial_\theta x_i (\theta-\theta_i) + \partial_\lambda x_i (\hat\lambda\!-\!\lambda_i)  \big], \label{eq:x_approx}
\end{align}
where $\alpha_i(\theta)$ are weights described in \cref{section:weights}, and
\begin{align}
u_i&=\lambda_i+G(\theta_i)x_i-h(\theta_i), \label{eq:u_i_definition:u} \\
du_i&=d\lambda_i + dG(\theta_i)x_i + G(\theta_i)dx_i - dh(\theta_i), \label{eq:u_i_definition:du} \\
\partial_\lambda x_i & = -\begin{bmatrix} I_{n_x} & 0_{n_x\times\nq} \end{bmatrix} K(\theta_i)^{-1} \begin{bmatrix} G(\theta_i)^\top \\ 0_{\nq\times\nn} \end{bmatrix}, \label{eq:dlambda_x} \\
\partial_\theta x_i & = dx_i - \partial_\lambda x_i\, d\lambda_i. \label{eq:dtheta_x}
\end{align}
\end{subequations}
Here, $\partial_\theta x_i$ and $\partial_\lambda x_i$ are the partial derivatives of $x(\theta,\lambda)$ at $(\theta_i,\lambda_i)$.
The first follows by differentiating \cref{eq:solution_structure:xmu} with respect to $\lambda$, and the second by applying the chain rule to $x(\theta)=x(\theta,\lambda(\theta))$, which gives $dx_i = \partial_\theta x_i + \partial_\lambda x_i\, d\lambda_i$.
Since $x(\theta,\lambda)$ is affine in $\lambda$, the expansion in $\lambda$ in \cref{eq:x_approx} is exact.

The approximation $\hat{\mu}(\theta)$ of $\mu(\theta)$, needed in \cref{section:data_collection}, can be obtainined by replacing $x$ with $\mu$ in \cref{eq:x_approx,eq:dlambda_x,eq:dtheta_x}.

\begin{figure*}
\centering
\begin{tikzpicture}[
  font=\small,
  node distance=4mm and 5mm,
  >={Stealth[length=2mm]},
  arrow/.style={->, thick, gray3},
  block/.style={draw, thick, rounded corners=2pt, align=center, minimum height=13mm, inner sep=4pt},
  offline/.style={block, draw=blue2, fill=blue5, text width=26mm},
  data/.style={block, draw=red2, fill=red4, text width=34mm},
  online/.style={block, draw=orange2, fill=orange4, text width=21mm},
  output/.style={block, draw=red2, fill=red4, text width=19mm},
  phase/.style={rounded corners=4pt, inner sep=3mm},
  phaselabel/.style={font=\small\bfseries, rotate=90, anchor=center},
]

\node[offline] (solve) {Solve \cref{eq:qp}\\ $x_i,\,\lambda_i,\,\mu_i$};
\node[offline, right=of solve] (sens) {Sensitivities\\ \cref{eq:sensitivity} and \cref{eq:u_i_definition:du}-\cref{eq:dtheta_x}\\ $dx_i,\,d\lambda_i,\,\partial_\theta x_i,\,\partial_\lambda x_i$};
\node[data, right=of sens] (data) {Data set $\mathcal{D}$\\ $\theta_i,\, x_i,\, \lambda_i,\, u_i,\, du_i$,\\ $\partial_\theta x_i,\, \partial_\lambda x_i$};
\node[left=8mm of solve] (thetai) {$\{\theta_i\}_{i=1}^{M}$};

\draw[arrow] (thetai) -- (solve);
\draw[arrow] (solve) -- (sens);
\draw[arrow] (sens) -- (data);

\node[online, below=19mm of solve.south west, anchor=north west] (alpha) {Weights\\ $\alpha_i(\theta)$};
\node[online, right=of alpha] (u) {Dual step\\ $\hat u(\theta)$ via \cref{eq:u_expansion}};
\node[online, text width=23mm, right=of u] (lambda) {Projection\\ $\hat\lambda(\theta)=[\hat u(\theta)]_+$};
\node[online, right=of lambda] (x) {Primal step\\ $\hat x(\theta)$ via \cref{eq:kkt:reduced}};
\node[left=8mm of alpha] (theta) {$\theta$};

\draw[arrow] (theta) -- (alpha);
\draw[arrow] (alpha) -- (u);
\draw[arrow] (u) -- (lambda);
\draw[arrow] (lambda) -- (x);

\coordinate (lbelow) at ($(lambda.south)+(0,-2.5mm)$);
\coordinate (tip) at ($(x.east)+(18mm,0)$);
\coordinate (lab) at ($(x.east)!0.6!(tip)$);
\draw[arrow] (x.east) -- (tip);
\draw[arrow] (lambda.south) -- (lbelow) -- (tip |- lbelow);
\node[above, inner sep=2pt] at (lab) {$\hat x(\theta)$};
\node[above, inner sep=2pt] at (lab |- lbelow) {$\hat\lambda(\theta)$};

\coordinate (bus) at ($(data.south)!0.45!(data.south |- x.north)$);
\draw[thick, red2] (data.south) -- (bus);
\draw[thick, red2] (bus -| alpha.north) -- (bus -| x.north);
\foreach \n in {alpha, u, x}
  \draw[->, thick, red2] (bus -| \n.north) -- (\n.north);

\coordinate (west) at ($(thetai.west)+(-6mm,0)$);
\coordinate (east) at (x.east);
\begin{scope}[on background layer]
  \node[phase, fill=blue6, fit=(west |- solve)(east |- solve)(thetai)(solve)(sens)(data)] (offbox) {};
  \node[phase, fill=orange5, fit=(west |- alpha)(east |- alpha)(theta)(alpha)(u)(lambda)(x)(lbelow)] (onbox) {};
\end{scope}
\node[phaselabel, text=blue2] at ($(offbox.west)+(4mm,0)$) {Offline};
\node[phaselabel, text=orange2] at ($(onbox.west)+(4mm,0)$) {Online};

\end{tikzpicture}
\caption{Schematic overview of \cref{alg:approximation}.}
\label{fig:approximation_scheme}
\end{figure*}
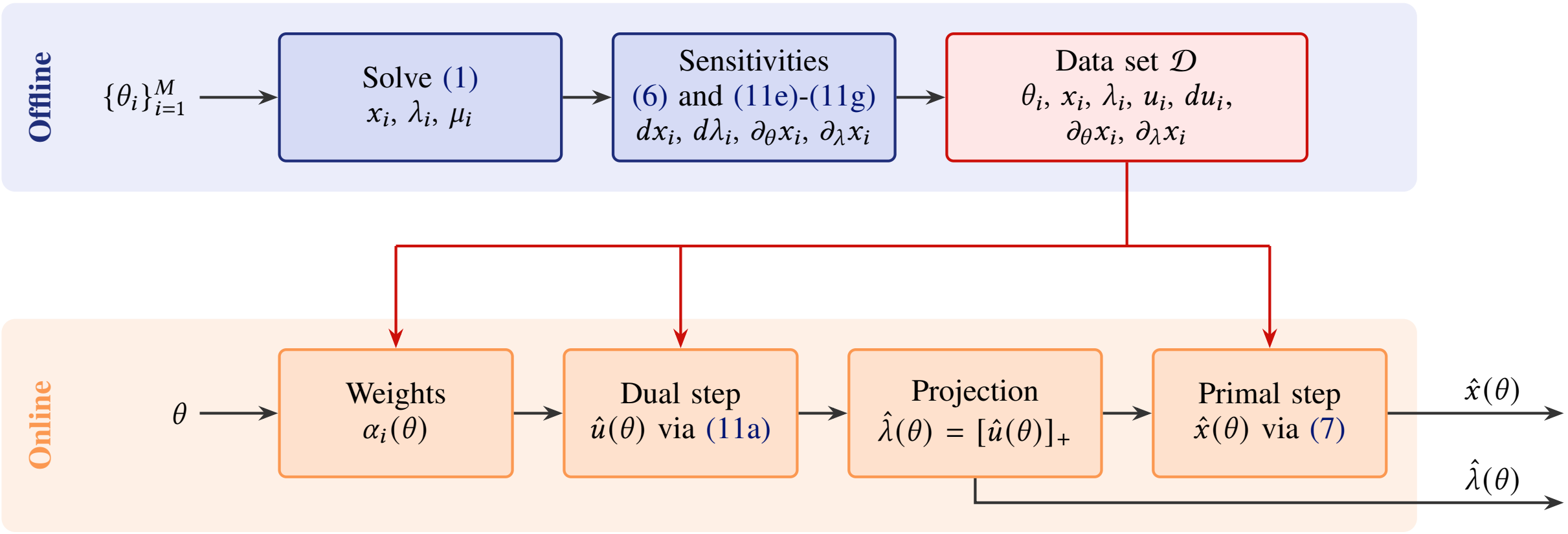

The approach is summarized in \cref{fig:approximation_scheme} and \cref{alg:approximation}.

\begin{algorithm}[hb!]
\caption{Fast Approximation of \cref{eq:qp}}\label{alg:approximation}
\begin{algorithmic}[1]
\Statex\hspace*{-\algorithmicindent-0.45em} \textit{Offline phase}
\Require training points $\{\theta_i\}_{i\in[1,M]}$
\For{$i=1,\dots,M$}
  \State Solve \cref{eq:qp} at $\theta_i$ to obtain $(x_i,\lambda_i,\mu_i)$
  \State Compute $(dx_i,d\lambda_i,d\mu_i)$ by solving \cref{eq:sensitivity} at $\theta_i$
  \State Compute $u_i$ and $du_i$ via \cref{eq:u_i_definition:u,eq:u_i_definition:du}
  \State Compute $\partial_\theta x_i$ and $\partial_\lambda x_i$ via \cref{eq:dlambda_x,eq:dtheta_x}
\EndFor
\State Store $\mathcal{D}=\{(\theta_i,x_i,\lambda_i,u_i,du_i,\partial_\theta x_i,\partial_\lambda x_i)\}_{i\in[1,M]}$
\Statex
\Statex\hspace*{-\algorithmicindent-0.45em} \textit{Online phase}
\Require parameter $\theta$, data set $\mathcal{D}$
\State Compute the weights $\alpha_i(\theta)\geq 0$ for all $i\in[1,M]$
\State $\hat u(\theta) \gets \sum_{i=1}^{M} \alpha_i(\theta) \left[ u_i + du_i (\theta-\theta_i) \right]$
\State $\hat \lambda(\theta) \gets [\hat u(\theta)]_+$
\State $\hat x(\theta) \gets \sum_{i=1}^{M} \alpha_i(\theta) \big[ x_i + \partial_\theta x_i (\theta-\theta_i) + \partial_\lambda x_i (\hat\lambda(\theta)-\lambda_i) \big]$
\State \Return $\hat x(\theta)$, $\hat\lambda(\theta)$
\end{algorithmic}
\end{algorithm}

If the matrices $K(\theta)$ and $G(\theta)$ in \chg{\cref{eq:kkt:reduced}} are constant, \cref{eq:x_approx} simplifies significantly, as we show next.

\begin{example}[Linear MPC, continued]\label{example:linear_mpc_continued}
In the linear-quadratic MPC problems of \cref{example:linear_mpc}, $P$, $A$, $G$, and $h$ are constant, and $q$ and $b$ are affine in $\theta$.
For a fixed active set $\mathcal{I}$, the sensitivity condition in \cref{eq:sensitivity} reduces to
\begin{subequations}
\label{eq:sensitivity:linear_mpc}\begin{align}
\begin{bmatrix} P & G_\mathcal{I}^\top & A^\top \\ A & 0_{\nq \times |\mathcal{I}|} & 0_{\nq \times \nq} \\ G_\mathcal{I} & 0_{|\mathcal{I}| \times |\mathcal{I}|} & 0_{|\mathcal{I}| \times \nq} \end{bmatrix}
\begin{bmatrix} d\x \\ d\lambda_\mathcal{I}(\theta) \\ d\m \end{bmatrix} & =
- \begin{bmatrix} dq \\ -db \\ 0_{|\mathcal{I}| \times n_\theta} \end{bmatrix}, \label{eq:sensitivity:linear_mpc:active} \\
d \lambda _{\bar{\mathcal{I}}}(\theta) & = 0_{|\bar{\mathcal{I}}| \times n_\theta}.
\end{align}
\end{subequations}
Let $\tilde{K}$ be the matrix on the left hand-side of \cref{eq:sensitivity:linear_mpc:active}, and let its inverse be partitioned as $\tilde{K}^{-1}=(\tilde{K}_x,\tilde{K}_\lambda,\tilde{K}_\mu)$.
Upon inverting $\tilde{K}$, \cref{eq:sensitivity:linear_mpc:active} yields $dx = -\tilde{K}_x (dq, -db, 0_{|\mathcal{I}| \times n_\theta})$, and $d \lambda_\mathcal{I} = -\tilde{K}_\lambda (dq, -db, 0_{|\mathcal{I}| \times n_\theta})$, $d \lambda_{\bar{\mathcal{I}}} = 0_{|\bar{\mathcal{I}}| \times n_\theta}$, showing that $dx$ and $d\lambda$ are constant as long as $\mathcal{I}$ does not change.
Replacing in \cref{eq:u_i_definition:du} yields $du_i = d \lambda_i + G d x_i$.

Similarly, $K$ is constant and $m(\theta,\lambda)$ is affine in $(\theta,\lambda)$, with $\partial_\lambda m=(-G^\top,0_{\nq \times \nn})$ and $\partial_\theta m=(-dq,db)$.
Solving \cref{eq:kkt:reduced} thus yields
\begin{align*}
\partial_\theta x & = -\begin{bmatrix} I_{n_x} & 0_{n_x \times \nq} \end{bmatrix} K^{-1} \begin{bmatrix} dq \\ -db \end{bmatrix}, \\
\partial_\lambda x & = -\begin{bmatrix} I_{n_x} & 0_{n_x \times \nq} \end{bmatrix} K^{-1} \begin{bmatrix} G^\top \\ 0_{\nq \times \nn} \end{bmatrix},
\end{align*}
showing that $\partial_\theta x$ and $\partial_\lambda x$ are constant.
Moreover, since the solution of \cref{eq:kkt:reduced} is $x(\theta,\lambda)=\bar x+{}\partial_\theta x\,\theta+\partial_\lambda x\,\lambda$, with $\bar x:=\begin{bmatrix} I_{n_x} & 0_{n_x\times\nq}\end{bmatrix}K^{-1}(-q(0),b(0))$, so that $x_i=\bar x+{}\partial_\theta x\,\theta_i+\partial_\lambda x\,\lambda_i$, \cref{eq:x_approx} simplifies to
\begin{align*}
\hat{x}(\theta) = \bar x+{}\partial_\theta x\,\theta + \partial_\lambda x\,\hat\lambda(\theta),
\end{align*}
independently of the weights $\alpha_i(\theta)$.
Hence, $x_i$, $\partial_\theta x_i$, and $\partial_\lambda x_i$ need not be stored for each training point, and the error $\hat{x}(\theta)-\x=\partial_\lambda x\,(\hat\lambda(\theta)-\l)$ is entirely due to $\hat\lambda(\theta)$.
\end{example}

\subsection{Choice of Weights}\label{section:weights}

The weights $\alpha_i(\theta) \geq 0$ are responsible for assigning relative importance to each point in the training set.
They should be chosen according to some form of distance between $\theta$ and each $\theta_i$, assigning a higher $\alpha_i$ to those $\theta_i$ that are closest to $\theta$, and always satisfying $\sum_{i=1}^{M} \alpha_i(\theta)=1$.
In the seminal TPWL paper \cite{Rewienski2003}, the authors propose a simple approach based on the softmax function applied to the distances $\|\theta-\theta_i\|$
\begin{align}\label{eq:metric:output}
\alpha_i(\theta) = \frac{\operatorname*{exp}(-\|\theta-\theta_i\|_L)}{\sum_{j=1}^{M} \operatorname*{exp}(-\|\theta-\theta_i\|_L)},
\end{align}
where $L=\operatorname*{diag}(\ell_1,\dots,\ell_{n_\theta}) \succ 0$ is a scaling matrix used to normalize the scales of each component of $\theta$, ensuring that each entry is comparable.
A natural choice for each $\ell_k$ is the expected range of values of the $k$-th component of $\theta$.

Evaluating \cref{eq:metric:output} is cheap, only requiring norms and the exponential function.
However, distance in the parameter space may not be the most representative measure of closeness between approximation solution.
We therefore propose the following alternative, where closedness is measured by how well the stored solution $(x_i,\lambda_i,\mu_i)$ satisfies the KKT conditions of \cref{eq:qp} at $\theta$:
\begin{subequations}
\label{eq:metric:kkt}\begin{align}
\alpha_i(\theta) &= \frac{\operatorname*{exp}(-\|r_i(\theta)\|_\Gamma)}{\sum_{j=1}^{M} \operatorname*{exp}(-\|r_j(\theta)\|_\Gamma)} \\  
r_i(\theta) & = \begin{bmatrix}
P(\theta)x_i + q(\theta) + G(\theta)^\top \lambda_i +A(\theta)^\top \mu_i \\
A(\theta)x_i - b(\theta) \\
[G(\theta)x_i - h(\theta)]_+
\end{bmatrix},
\end{align}
\end{subequations}
where $\Gamma \succeq 0$ is a user-defined diagonal matrix that mirrors the role of $L$ in \cref{eq:metric:output}, serving two purposes. 
First, it determines how sharp the softmax blending is: scaling up $\Gamma$ concentrates the weight on the best candidate, while scaling down spreads the weight more uniformly.
Second, it assigns different relative weights to different components of $r_i(\theta)$, which is especially useful when prior knowledge indicates that some of them matter more than others.
Compared to distance-based weights, our approach is more effective as it measures the true residual of each candidate, at the price of a few matrix-vector products per training point.
To further reduce the complexity of \cref{eq:metric:kkt}, we can limit the all sums in \cref{eq:approximation} to the $\kappa \ll M$ samples $\theta_i$ closest to $\theta$, measured in the scaled distance $\|L^{-1}(\theta-\theta_i)\|$.

\subsection{Learning on the Fly}\label{section:data_collection}

Constructing the dataset $\mathcal{D}$ can be challenging: each added data-point occupies memory and leads to increased computational complexity, especially when evaluating the sums in \cref{eq:x_approx,eq:u_expansion}.
Moreover, adding one data-point requires solving \cref{eq:qp} and differentiating its solution, which is generally computationally expensive.

To ensure that only data-points that are sufficiently different from existing ones are included in $\mathcal{D}$, we can deploy our approximation scheme and only include new points in $\mathcal{D}$ if the KKT residual of the current approximation is larger than a prescribed threshold.
This allows us to significantly reduce the number of collected data-points at the cost of a single KKT evaluation.
Given the approximation $\hat{x}(\theta)$, $\hat{\lambda}(\theta)$, and $\hat{\mu}(\theta)$ (which we discussed at the end of \cref{section:approx}), we compute
\begin{align}\label{eq:residual_approx}
\hat{r}(\theta) = \begin{bmatrix}
P(\theta)\hat{x}(\theta) \!+\! q(\theta) \!+\! G(\theta)^\top \hat{\lambda}(\theta) \!+\! A(\theta)^\top \hat{\mu}(\theta) \\
A(\theta)\hat{x}(\theta) - b(\theta) \\
[G(\theta)\hat{x}(\theta) - h(\theta)]_+
\end{bmatrix},
\end{align}
which corresponds to the KKT conditions in \cref{eq:kkt}.
Dual feasibility $\lambda(\theta) \geq 0$ is omitted since it is satisfied by design.
If needed, complementarity can also be monitored by appending $\hat{\lambda}(\theta) \circ [G(\theta)\hat x(\theta)-h(\theta)]$ to $\hat{r}(\theta)$.
The point $\theta$ is added to $\mathcal{D}$ whenever $\|\hat{r}(\theta)\|_\Gamma> \tau$, where $\tau>0$ is a user-defined tolerance and $\Gamma \succeq 0$ is a non-negative diagonal scaling.

\begin{figure*}
\centering
\begin{tikzpicture}[
  font=\small,
  node distance=4mm and 5mm,
  >={Stealth[length=2mm]},
  arrow/.style={->, thick, gray3},
  block/.style={draw, thick, rounded corners=2pt, align=center, minimum height=13mm, inner sep=4pt},
  offline/.style={block, draw=blue2, fill=blue5, text width=26mm},
  data/.style={block, draw=red2, fill=red4, text width=34mm},
  online/.style={block, draw=green1, fill=green4},
  decision/.style={block, dashed, draw=green1, fill=green4, text width=26mm},
  lbl/.style={font=\footnotesize, text=gray4},
  phase/.style={rounded corners=4pt, inner sep=3mm},
  phaselabel/.style={font=\small\bfseries, rotate=90, anchor=center},
]

\node[online, text width=34mm] (approx) {Approximation\\ $\hat x(\theta_j),\,\hat\lambda(\theta_j),\,\hat\mu(\theta_j)$\\ via \cref{alg:approximation}};
\node[online, text width=26mm, right=of approx] (res) {KKT residual\\ $\rho_j=\|\hat r(\theta_j)\|$\\ via \cref{eq:residual_approx}};
\node[decision, right=of res] (dec) {Check\\ $\rho_j>\tau$\,?};
\node[left=8mm of approx] (theta) {$\theta_j$};

\draw[arrow] (theta) -- (approx);
\draw[arrow] (approx) -- (res);
\draw[arrow] (res) -- (dec);

\node[offline, below=14mm of dec] (solve) {Solve \cref{eq:qp}\\ $x_j,\,\lambda_j,\,\mu_j$};
\node[offline, below=14mm of res] (sens) {Sensitivities\\ \cref{eq:sensitivity} and \cref{eq:u_i_definition:du}-\cref{eq:dtheta_x}\\ $u_j,\,du_j,\,\partial_\theta x_j,\,\partial_\lambda x_j$};
\node[data, below=14mm of approx] (data) {Data set\\ $\mathcal{D}\gets\mathcal{D}\cup\{(\theta_j,x_j,\lambda_j,$\\ $u_j,du_j,\partial_\theta x_j,\partial_\lambda x_j)\}$};

\draw[arrow] (dec) -- node[lbl, right] {yes} (solve);
\draw[arrow] (solve) -- (sens);
\draw[arrow] (sens) -- (data);
\draw[->, thick, red2] (data) -- (approx);

\coordinate (top) at ($(approx.north)+(0,6mm)$);
\draw[arrow] (dec.north) |- (top -| theta) node[lbl, pos=0.75, below] {no: discard $\theta_j$} -- (theta.north);
\node[lbl, below=1mm of theta] {$j\gets j+1$};

\coordinate (west) at ($(theta.west)+(-6mm,0)$);
\coordinate (east) at (dec.east);
\begin{scope}[on background layer]
  \node[phase, fill=green5, fit=(west |- approx)(east |- approx)(theta)(approx)(res)(dec)(top)] (scrbox) {};
  \node[phase, fill=blue6, fit=(west |- data)(east |- data)(data)(sens)(solve)] (updbox) {};
\end{scope}
\node[phaselabel, text=green1] at ($(scrbox.west)+(4mm,0)$) {Screening};
\node[phaselabel, text=blue2] at ($(updbox.west)+(4mm,0)$) {Update};

\end{tikzpicture}
\caption{Schematic overview of \cref{alg:data_collection}.}
\label{fig:data_collection}
\end{figure*}
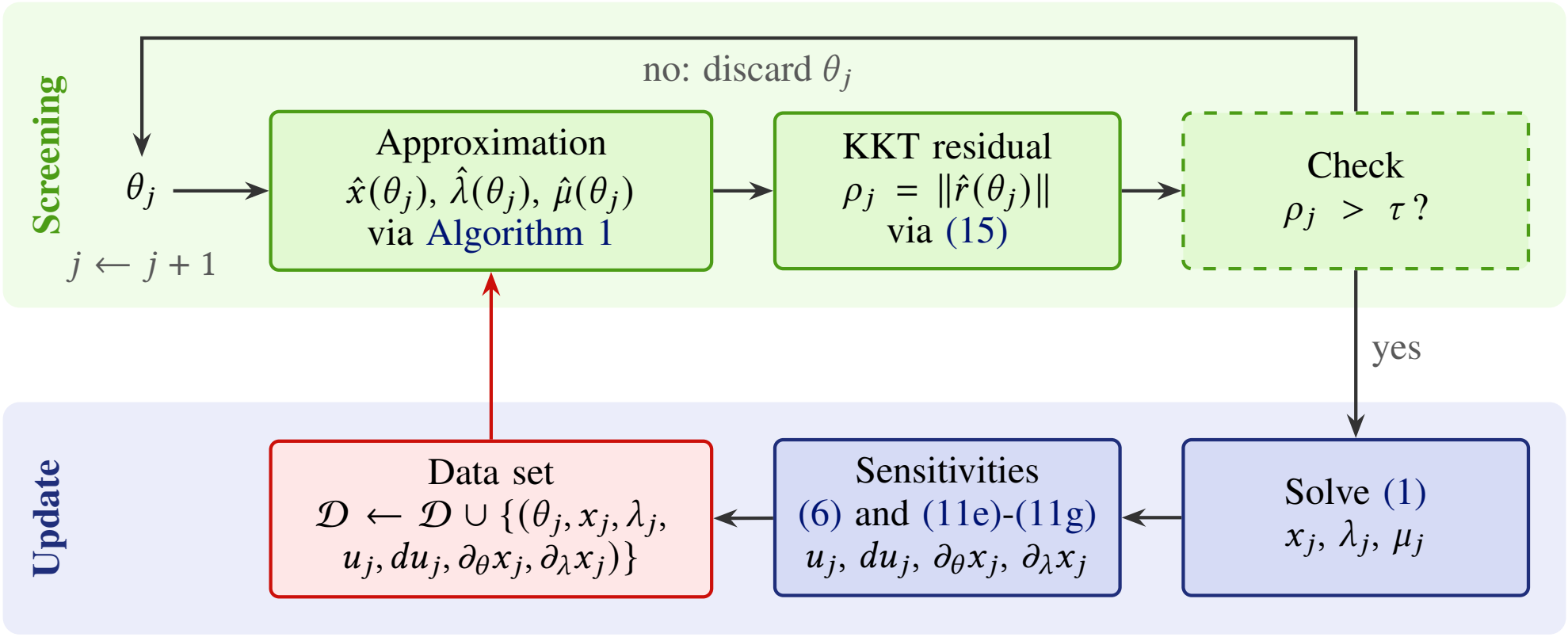

The procedure is summarized in \cref{alg:data_collection} and \cref{fig:data_collection}.

\begin{algorithm}
\caption{Automatic Data Collection}\label{alg:data_collection}
\begin{algorithmic}[1]
\Require parameters $\{\theta_j\}_{j\in[1,N]}$, $\tau>0$, $\Gamma \succeq 0$.
\State Compute $(x_1,\lambda_1,u_1,du_1,\partial_\theta x_1,\partial_\lambda x_1)$ at $\theta_1$ as in the offline phase of \cref{alg:approximation}
\State $\mathcal{D}\gets\{(\theta_1,x_1,\lambda_1,u_1,du_1,\partial_\theta x_1,\partial_\lambda x_1)\}$
\For{$j=2,\dots,N$}
  \State Compute $\hat x(\theta_j)$, $\hat\lambda(\theta_j)$, $\hat{\mu}(\theta_j)$ with the online phase of \cref{alg:approximation} using $\mathcal{D}$.
  \State $\rho_j \gets \|\hat r(\theta_j)\|_\Gamma$ via \cref{eq:residual_approx}.
  \If{$\rho_j>\tau$}
    \State Compute $(x_j,\lambda_j,u_j,du_j,\partial_\theta x_j,\partial_\lambda x_j)$ at $\theta_j$ as in the offline phase of \cref{alg:approximation}
    \State $\mathcal{D}\gets\mathcal{D}\cup\{(\theta_j,x_j,\lambda_j,u_j,du_j,\partial_\theta x_j,\partial_\lambda x_j)\}$
  \EndIf
\EndFor
\State \Return $\mathcal{D}$
\end{algorithmic}
\end{algorithm}

\cref{alg:data_collection} can be run in closed loop: whenever the approximation is not sufficiently accurate, the full QP is solved and its optimal input applied to the system.
While the QP needs to be solved within the sampling time of the system, the sensitivity can be computed asynchronously, and the new point is added to $\mathcal{D}$ when it becomes available.
Data collection can continue as long as $\mathcal{D}$ is not compressed (see \cref{section:compression,section:compression_theta}); afterwards, $\mathcal{D}$ is frozen and only the online part of \cref{alg:approximation} is used.

\subsection{Compressing the Taylor Expansion}\label{section:compression}

The approximations in \cref{eq:u_expansion,eq:x_approx} follow the trajectory piecewise linearization approach of \cite{Rewienski2003}.
TPWL additionally projects each Taylor model onto a low-dimensional subspace using a Galerkin projection, reducing both the memory requirements and the computational complexity at deployment time.
Here, we apply compression separately to both \cref{eq:u_expansion} and \cref{eq:x_approx}, leaving the componentwise $[\cdot]_+$.

To form the lower-dimensional subspace, let
\begin{align*}
S_x &:= \begin{bmatrix} S_x^1 & \cdots & S_x^M \end{bmatrix}, && \quad && S_x^i := \begin{bmatrix} x_i & \partial_\theta x_i & \partial_\lambda x_i \end{bmatrix},\\
S_u &:= \begin{bmatrix} S_u^1 & \cdots & S_u^M \end{bmatrix}, && \quad && S_u^i := \begin{bmatrix} u_i & \partial u_i \end{bmatrix},
\end{align*}
so that $S_x \in \R^{n_x \times M(1+n_\theta+n_\text{in})}$ and $S_u\in\R^{n_\text{in} \times M(1+n_\theta)}$.
Let $V\in\R^{n_x \times r}$ be the matrix whose columns are the $r$ leading singular vectors of $S_x$, where $r$ is the smallest integer satisfying 
\begin{equation}\label{eq:tolerance}
  \frac{\sum_{j=1}^{r} \sigma_j^2}{\sum_{j} \sigma_j^2} \geq 1 - \varepsilon,
\end{equation}
for some tolerance $\varepsilon\in(0,1)$, and $\sigma_i$ are the associated singular values.
The range of $V$ captures at least a $1-\varepsilon$ fraction of the approximation while operating in a lower $r$-dimensional subspace. 
The projection satisfies $\|(I - VV^\top) S_x\|_F^2 = \sum_{j > r} \sigma_j^2$.
In a similar way, we can form a matrix $W\in\R^{n_\text{in} \times s}$ for some integer $s$.

Once $W$ and $V$ are available, we can form the reduced counterparts of $x_i$ and $u_i$ as follows
\begin{subequations}
\begin{align}
  \tilde{x}_i &:= V^\top x_i, &
  \partial_\theta \tilde{x}_i &:= V^\top \partial_\theta x_i, &
  \partial_\lambda \tilde{x}_i &:= V^\top \partial_\lambda x_i, \\
  \tilde{u}_i &:= W^\top u_i, &
  d\tilde{u}_i &:= W^\top du_i,
\end{align}
\end{subequations}
and replace \cref{eq:u_expansion} and \cref{eq:x_approx} with
\begin{subequations}
\begin{align}
\tilde{u}(\theta) &= \sum_{i=1}^{M} \alpha_i(\theta) \left[ \tilde{u}_i + d\tilde{u}_i (\theta - \theta_i) \right], \\
\hat{\lambda}(\theta) &= [W \tilde{u}(\theta)]_+, \label{eq:u_red} \\
\tilde{x}(\theta) &= \sum_{i=1}^{M} \alpha_i(\theta) \big[ \tilde{x}_i + \partial_\theta \tilde{x}_i (\theta - \theta_i) + \partial_\lambda \tilde{x}_i (\hat{\lambda} \!-\! \lambda_i) \big], \\
\hat{x}(\theta) &= V \tilde{x}(\theta). \label{eq:x_red}
\end{align}
\end{subequations}
Note that $V \tilde{x}(\theta)$ and $W \tilde{u}(\theta)$ are precisely the orthogonal projections of $\hat{x}(\theta)$ and $\hat{u}(\theta)$ onto $\operatorname*{range}V$ and $\operatorname*{range}W$, respectively.
The componentwise projection $[\cdot]_+$ is applied only after restoring to the full dimension $\mathbb{R}^{n_\text{in}}$, as this operation does not commute with $W$. 
Similarly, $\hat{\lambda} - \lambda_i$ does not lie in $\operatorname{range}(W)$ in general, so the input dimension of $\partial_\lambda \tilde{x}_i$ is not reduced.

With this compression, every training point is stored as a matrix of dimension $r(1+n_\theta+n_\text{in}) + s(1+n_\theta)$ instead of the full $n_x(1+n_\theta+n_\text{in}) + n_\text{in}(1+n_\theta)$.

\subsection{Compressing the Parameter Space}\label{section:compression_theta}

When $\theta$ is high-dimensional, the input dimension of each Taylor model can be compressed as well.
This technique mirrors to the one in \cref{section:compression} but acts on the columns of $du_i$ and $\partial_\theta x_i$ instead of their rows.
The two compressions are independent of each other and can be applied simultaneously.

The compression relies on the observation that the models do not directly depend on $\theta$, but rather on the differences $\theta-\theta_i$.
We therefore build a basis of the subspace spanned by $\theta-\theta_i$.
This is more efficient than constructing a basis for $\theta_i$ directly, which may contain directions that are shared among all points that would cancel out in $\theta-\theta_i$.

To construct the basis, we assume that a set of representative parameters $\{\bar\theta_j\}_{j\in[1,N]}$ is available.
These may be the training points $\{ \theta_i \}_{i\in[1,M]}$ themselves, but in general they need not be.
Let $\mathcal{N}_\kappa(\bar{\theta}_j) \subset [1,M]$ be the set of indices associated with the $\kappa$ training points that are closest to $\bar\theta_j$ (excluding $\bar{\theta}_j$ itself if it is a training point).
The uncompressed basis matrix is then given by
\begin{align*}
S_\theta := \begin{bmatrix} L^{-1}(\bar\theta_j-\theta_i) \end{bmatrix}_{j\in[1,N],\ i\in\mathcal{N}_\kappa(\bar\theta_j)} \in \R^{n_\theta \times NK},
\end{align*}
where $L$ was defined in \cref{section:weights}.
Note hat scaling is a crucial step to prevent components with large numerical range from dominating the leading singular vectors in the decomposition.

Upon fixing a dimension $n_\eta < n_\theta$ of the reduced subspace, let $\Phi\in\R^{n_\theta\times n_\eta}$ be the matrix whose columns are the $n_\eta$ leading left singular vectors of $S_\theta$.
The dimension $n_\eta$ can be chosen mirroring \cref{eq:tolerance}.
The reduced coordinates are:
\begin{align*}
  \eta := \Phi^\top L^{-1} \theta \in \R^{n_\eta}, ~~ \eta_i := \Phi^\top L^{-1} \theta_i.
\end{align*}
If $N\kappa$ is large, we can compute $\Phi$ from the eigendecomposition of $S_\theta S_\theta^\top$ without ever materializing $S_\theta$.
Replacing $\theta-\theta_i$ with $L\Phi(\eta-\eta_i)$ yields the reduced Jacobians
\begin{align*}
  du_i^\eta &:= du_i L\Phi \in \R^{n_\text{in}\times n_\eta},\\
  \partial_\eta x_i &:= \partial_\theta x_i L\Phi \in \R^{n_x\times n_\eta}.
\end{align*}
The approximation in \cref{eq:u_expansion,eq:x_approx} then becomes
\begin{align*}
  \hat u(\theta) &= \sum_{i=1}^{M} \alpha_i(\theta) \left[ u_i + du_i^\eta (\eta - \eta_i) \right], \\
  \hat\lambda(\theta) &= [\hat u(\theta)]_+, \\
  \hat x(\theta) &= \sum_{i=1}^{M} \alpha_i(\theta) \left[ x_i + \partial_\eta x_i (\eta - \eta_i) + \partial_\lambda x_i (\hat\lambda(\theta) - \lambda_i) \right].
\end{align*}
The approximation error is driven by $\|(I-\Phi\Phi^\top)S_\theta\|_F^2=\sum_{k>n_\eta}\sigma_{\theta,k}^2$, where $\sigma_{\theta,k}$ are the singular values of $S_\theta$:
\begin{align*}
  du_i(\theta-\theta_i) - du_i^\eta(\eta-\eta_i) = du_i L \left( I - \Phi\Phi^\top \right) L^{-1}(\theta-\theta_i),
\end{align*}
and similarly for $x$.
The goal of the compression is to ensure that $\theta-\theta_i \approx L \Phi (\eta-\eta_i)$, which holds with equality whenever $L^{-1}(\theta-\theta_i) \in \operatorname*{range} \Phi$.

Note that both the residual-based weights in \cref{eq:metric:kkt} and the residual in \cref{eq:residual_approx} used in \cref{section:data_collection} are evaluated with the full, uncompressed $\theta$, to ensure that errors introduced by the projection are detected, rather than hidden.

Each training point stores $\eta_i\in\R^{n_\eta}$ instead of $\theta_i$, and each Jacobian has $n_\eta$ columns rather than $n_\theta$.
Online, computing $\eta$ costs $n_\theta n_\eta$ operations per query, whereas the Taylor models of each candidate cost $(n_\text{in}+n_x)n_\eta$ instead of $(n_\text{in}+n_x)n_\theta$ operations.
Combined with \cref{section:compression}, $W$ and $V$ are applied to the reduced Jacobians, so that each training point requires $r(1+n_\eta+n_\text{in})+s(1+n_\eta)$ entries.

\section{Experiments}\label{sec:experiments}
We test our scheme on two examples.
First, we consider a linear-quadratic MPC problem where the parameters enter on the right hand-side of cost and constraints, as in \cref{example:linear_mpc}.
Next, we consider a more involved nonlinear example linearized with the real-time iteration of \cref{example:rti}.

\subsection{Scenario MPC}\label{sec:exp_scenario}

We consider a two-dimensional system consisting of a mass with friction.
The state is $x_t = (p_t,v_t)$ where $p_t$ and $v_t$ denote the position and the velocity at time-step $t$, respectively.
The discrete-time dynamics are obtained by discretizing the continuous time ODE
\begin{subequations}
\begin{align}
\dot{p}(t) & = v(t), \\
m \dot{v}(t) & = u(t) - cv(t) + w(t),\label{eq:ex1:continuous_dynamics:velocity}
\end{align}
\end{subequations}
using Euler's scheme with a sampling time of $0.1\,\text{s}$.
In \cref{eq:ex1:continuous_dynamics:velocity}, $m$ and $c$ are the uncertain mass and friction of the system, and $u(t)$ is the acceleration.
In addition, the plant is affected by a random additive disturbance $w_t \in \R^2$.

To ensure robustness to uncertainty and noise, we generate $S = 200$ scenarios by sampling the uncertain elements $m \sim \mathcal{U}(0.8, 1.2)$, $c \sim \mathcal{U}(0.3, 0.7)$, and a zero-mean Gaussian disturbance trajectory $\{ w_k^j \}_{t\in[0,T-1]}$, with covariance $(0.005,0.02)$.
We then set up a scenario MPC with horizon $N=10$ where the first input $u_{0|t}$ is shared by all scenarios, and all subsequent inputs $u_{k|t}^j$, for $k\in[1,N-1]$ and $j\in[1,S]$, are scenario dependent.
The goal is to reach the target reference $p_\text{ref}=0.8$ with zero velocity by minimizing the following quadratic cost
\begin{align*}
\mathcal{C}(\mathbf{x}_t, \mathbf{u}_t) = \frac{1}{2S} \sum_{j=1}^{S} \bigg[ \|x_{N|t}^j - x_\text{ref}\|_{S}^2 + \sum_{k=0}^{N-1} \ell(x_{k|t}^j,u_{k|t}^j) \bigg],
\end{align*}
where $\ell(x_{k|t}^j,u_{k|t}^j) = \|x_{k|t}^j - x_\text{ref}\|_Q^2 + \|u_{k|t}^j\|_R^2$, $S$ is the solution of the discrete-time algebraic Riccati equation, and
$$\mathbf{x}_t=\{ x_{k|t}^j \}_{k\in[0,N]}^{j\in[1,S]}, \quad \mathbf{u}_t=\{ u_{k|t}^j \}_{k\in[0,N-1]}^{j\in[1,S]}.$$
Additionally, we require $|p_{k|t}^j|$, $|v_{k|t}^j|$, and $|u_{k|t}^j|$ to be at most $1$ on every scenario.
The resulting QP is given by
\begin{align*}
\operatorname*{minimize}_{\mathbf{x}_t, u_{0|t}, \mathbf{u}_t} & ~~ \mathcal{C}(\mathbf{x}_t, \mathbf{u}_t) \\
\text{subject to} & ~~ x_{k+1|t}^j = A_j x_{k|t}^j + B_j u_{k|t}^j + w_k^j,~ k \in [0, N-1], \\
& ~~ \|x_{k|t}^j\|_\infty \leq 1,~ k \in [1, N], \\
& ~~ |u_{k|t}^j| \leq 1,~ k \in [0, N-1], \\
& ~~ x_{0|t}^j = x_t, ~ u_{0|t}^j = u_{0|t}, j \in [1,S],
\end{align*}
where $(A_j, B_j)$ is the discretization of the dynamics with mass $m_j$ and friction $c_j$ of the $j$-th scenario.
The problem has $5801$ decision variables, $4000$ equality constraints, and $11602$ inequality constraints, with $\theta$ entering the problem linearly on the right hand-side of the equality constraints.

\begin{figure}[b]
	\centering
	\includegraphics{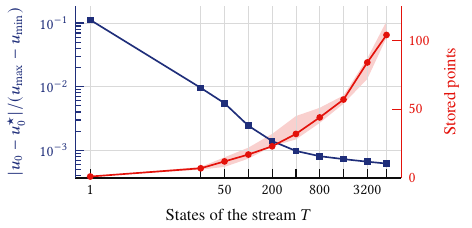}
	\caption{95th percentile of the relative input error over all feasible grid points (left axis), and number of stored points (right axis), versus the number of visited states.}
	\label{fig:scenario_stream}
\end{figure}

Following \cref{example:linear_mpc_continued}, we exploit the fact that $K$ is constant and factorize it once offline; the only information that has to be stored are the pairs of $u_i$ and $du_i$.

We evaluate the approximation on a grid of $81 \times 81$ points spanning the interval $[-1, 1]^2$, excluding the points where the MPC is infeasible.
We collect data online using \cref{alg:data_collection} on a set of initial conditions drawn uniformly from the grid.
We limit the capacity to $256$ points and only use the closest $\kappa=8$ points (in the Euclidean sense) when computing the TPWL approximations in \cref{eq:u_expansion,eq:x_approx}.
After visiting a total of $T$ initial conditions, we stop the learning process and evaluate the relative input error $|u_0 - u_0^\star| / (u_{\max} - u_{\min})$ on all feasible grid points.

\begin{figure}[t]
	\centering
	\includegraphics{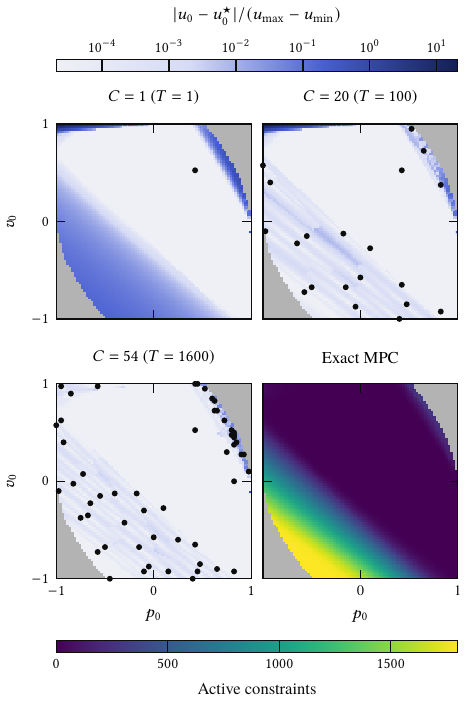}
	\caption{Relative input error over the grid with $T \in \{ 1,100,1600 \}$ visited states (stored points are represented as dots), and number of active constraints of the exact MPC (bottom right).}
	\label{fig:scenario_map}
\end{figure}

\cref{fig:scenario_stream} reveals that the 95th percentile of the relative input error quickly decreases from $10\%$ to $1\%$ with less than $20$ stored points, further decreasing to $0.1\%$ and below for a larger dataset.
In \cref{fig:scenario_map} we report the relative error across the grid for different numbers of stored points ($C=\{ 1,20,54 \}$).
Each dot correspond to a point in the dataset.
Observe how a single point in the region where no constraints are active is enough to eliminate the approximation error on a large area, and that more points are needed to reduce the error elsewhere.
In particular, the number of stored points is much smaller than the number of visited states ($T=\{ 1,100,1600 \}$), since most visited states are already well approximated.
The bottom right plot show the number of active constraints on each point in the grid, which far exceeds the maximum number of points stored $C=54$.
In total, the number of distinct active sets on the grid amounts to \numactivesets{figures/scenario_map/data/map_grid.dat}, each of which corresponds to a separate region and would require its own affine control law in classic explicit MPC.

\subsection{Dubins Car}\label{sec:exp_dubins}

\begin{figure*}[t!]
	\centering
	\includegraphics{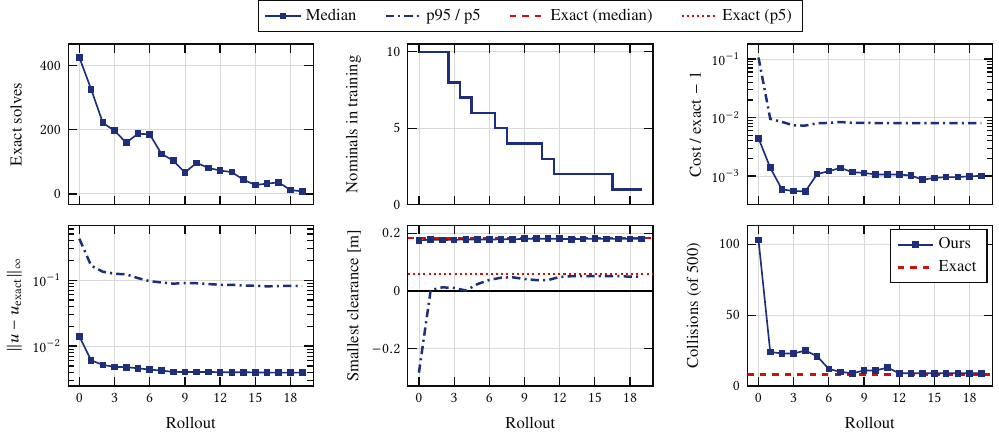}
	\caption{Exact solves per rollout and nominal trajectories still collecting data (top left and center), and relative closed-loop cost, input error, smallest clearance to the obstacles, and collisions of the test closed loops, versus the number of rollouts. Solid: median; dotted: 95th (5th for the clearance) percentile; dashed: exact MPC.}
	\label{fig:dubins_rollouts}

	\vspace{1em}

	\includegraphics{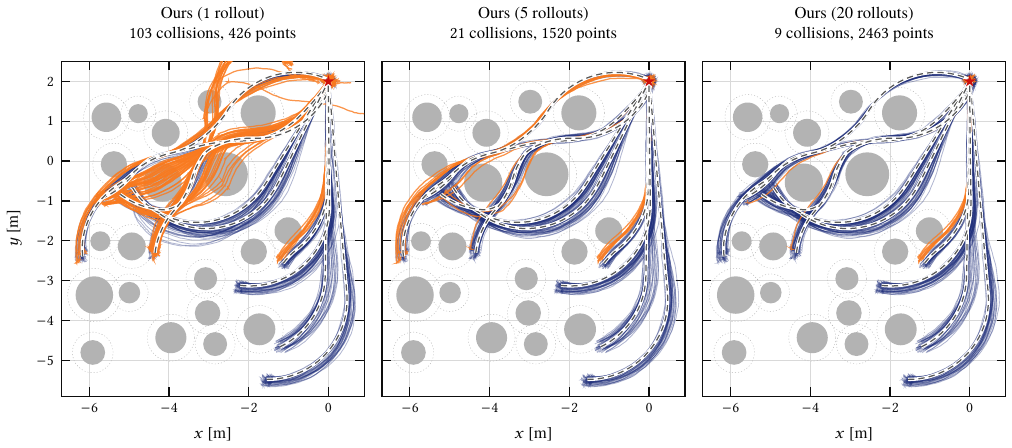}
	\caption{Test closed loops of the approximation after the noise-free rollout, after rollout $5$, and at the end of the data collection. Dashed: nominal trajectories; orange: collisions; dotted circles: safety margin.}
	\label{fig:dubins_trajectories}
\end{figure*}

We now consider a three-dimensional Dubins car where the state $x_t=(p_t,\psi_t) \in \R^3$ comprises the car position $p_t \in \R^2$ and the heading $\psi\in\R$, and the input $u_t=(v_t,\omega_t)\in\R^2$ comprises the speed $v_t \in [0,2]$ and the turn rate $\omega_t \in [-1,1]$.
The nominal discrete-time dynamics are obtained by discretizing the continuous dynamics
\begin{subequations}
\begin{align}
\dot{p}(t) & = v(t) (\cos \psi(t), \sin \psi(t)),\\
\dot{\psi}(t) & = \omega(t),
\end{align}
\end{subequations}
using a Runge-Kutta 4 scheme with sampling time $0.05\,\text{s}$.
The plant is affected by additive noise sampled uniformly from the interval $[-0.01, 0.01]^3$.
The goal is to reach the position $(0,2)$ with a heading of zero degrees, that is, to reach the state $x_\text{ref}=(0,2,0)$.
Circular obstacles are scattered across the state space, which the car must avoid.
To improve robustness, we introduce a safety margin of $0.2\,m$, obtaining the constraint
\begin{align}\label{eq:dubins:obstacle}
\|p_t - c_i\|_2 \geq r_i + 0.2,~~ i \in [1, 20],
\end{align}
where $c_i \in \R^2$ and $r_i > 0$ are the center and the radius of the $i$-th obstacle.
We first start by sampling $M=10$ initial states $\{ x_0^j \}_{j\in[1,M]}$ that do not collide with the obstacles, and solve a nonlinear trajectory optimization problem that steers the car to the target safely.
We then record the optimal state trajectories $\{ x^{j,*} \}_{j\in[1,M]}$, where $x^{j,*}=(x_0^{j,*},\dots,x_T^{j,*})$ for each $j$, where $T=200$.
The MPC is then tasked to track the nominal trajectory while rejecting the random noise, by minimizing the following cost
\begin{align*}
\|x_{N|t} - x_{t+N}^{j,*}\|_S^2 + \sum_{k=0}^{N-1} \Big( \|x_{k|t} - x_{t+k}^{j,*}\|_Q^2 + \|u_{k|t} - u_{t+k}^{j,*}\|_R^2 \Big),
\end{align*}
with $N=30$, where $Q \succeq 0$, $R \succ 0$, and $S \succ 0$ are the stage and terminal weights.
The dynamics are linearized using the real-time iteration strategy described in \cref{example:rti} along the shifted prediction of the previous time-step.
The obstacle constraints \cref{eq:dubins:obstacle} are linearized in a similar manner and softened with slack variables to ensure feasibility.
The resulting parameter $\theta \in \mathbb{R}^{306}$ contains the current state, the reference, and the linearization point.
For each nominal trajectory we construct a data-set using \cref{alg:data_collection}, using the best $\kappa=8$ candidates when evaluating \cref{eq:u_expansion,eq:x_approx}.
The first rollout is noise-free, while the subsequent ones start from an initial state selected uniformly at random from a $0.15\,\text{m}$ wide box around each $x_0^j$ and include additive noise.
We test the approximation after each rollout by sampling $50$ new initial states and noise trajectories, for a total of $500$ closed-loop simulations.
We compare against the exact MPC in terms of input error $\|u - u_\mathrm{exact}\|_\infty$ at the same $\theta$, relative closed-loop cost, and collisions.

\begin{figure}
	\centering
	\includegraphics{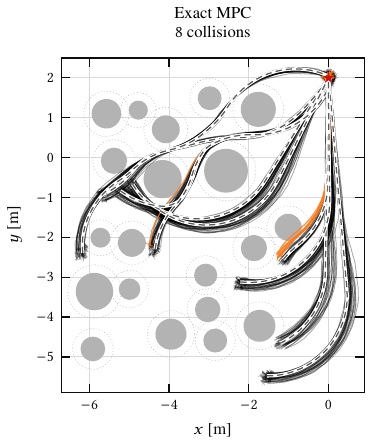}
	\caption{Test closed loops of the exact MPC. Dashed: nominal trajectories; orange: collisions; dotted circles: safety margin.}
	\label{fig:dubins_exact}
\end{figure}

\cref{fig:dubins_rollouts} reveals that the input error and the relative increase in cost quickly decrease with few rollouts: already after the first noisy rollout, the median relative cost increase drops from $0.44\%$ to $0.14\%$, with a 95th percentile below $1\%$, and the median input error settles around $4\cdot 10^{-3}$.
At the same time, the number of exact solves per rollout drops from $426$ to $8$, and only one nominal trajectory is still collecting data at the end, indicating that in only a few rollouts, our scheme collects enough data to construct a sufficiently accurate approximation.
After $20$ rollouts and $2463$ stored points, the approximate scheme is statistically very similar to the exact MPC, with a median relative suboptimality of $0.10\%$ and a 5th percentile clearance of $0.05\,\text{m}$, against $0.06\,\text{m}$ for the exact MPC.

In \cref{fig:dubins_trajectories} we show the closed-loop trajectories of our scheme for different number of rollouts.
As the number of training points grows, the qualitative behavior of the approximation converges to that of the exact MPC, shown in \cref{fig:dubins_exact}.
Due to the presence of the noise, the exact MPC collides in some trajectories ($8$ in total), whereas our scheme slightly increases this number to $9$ collisions.

\begin{figure}[t]
	\centering
	\chg{\includegraphics{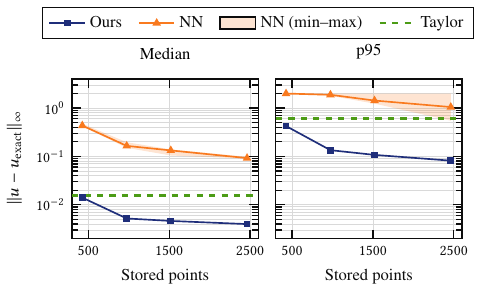}}
	\caption{Median (left) and 95th percentile (right) of the input error of our approximation (Ours), of neural networks trained on the same stored points (NN, median over $3$ seeds, band: min to max), and of a first-order Taylor expansion along the noise-free closed loop, versus the number of stored points.}
	\label{fig:dubins_benchmarks}
\end{figure}

\paragraph*{Comparison with other approximations.}
We compare our scheme with two baselines in \cref{fig:dubins_benchmarks}.
The first is a neural network trained using Adam on the same data as our method using both the solutions of the QP and their sensitivities \cite{Luken2023}.
To find the best architecture, we test multiple network architectures and Adam hyperparameters, and pick the best one.
The second benchmark is a simple first-order Taylor expansion of the MPC at each step of the noise-free closed loop of the exact MPC, which never requires stored points.
With the same data, the input error of our scheme is more than one order of magnitude smaller than that of the networks, with a median of $4.0\cdot 10^{-3}$ against $9.2\cdot 10^{-2}$ at the end of the data collection.
The Taylor expansion is accurate close to the noise-free trajectory, with a median error of $1.6\cdot 10^{-2}$, but its 95th percentile of $0.60$ is seven times that of our scheme ($8.2\cdot 10^{-2}$), since the noise drives the closed loops away from the expansion points.

\begin{figure}[t]
	\centering
	\chg{\includegraphics{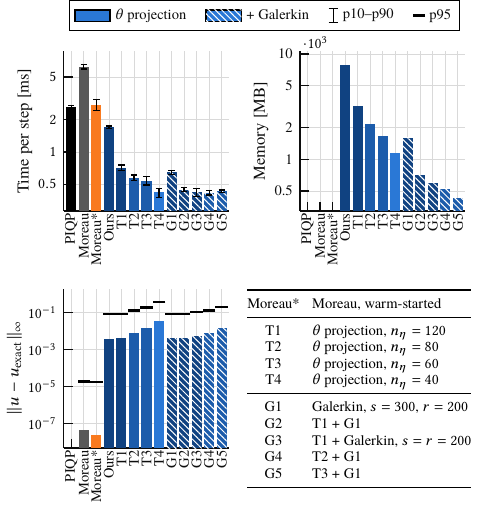}}
	\caption{Time per step, memory, and input error over $200$ test closed loops of the exact MPC solved with PIQP, Moreau, and warm-started Moreau, of our approximation (Ours), and of its compressed versions (bottom right). Bars: median; the input error is measured against PIQP.}
	\label{fig:dubins_compression}
\end{figure}

\paragraph*{Compression and computation time.} 
We now apply the compression technique of \cref{section:compression,section:compression_theta} to the MPC approximation at the end of the learning process.
We compare the approximate MPC and its compressed versions with the exact MPC on $200$ out-of-sample test closed-loops in \cref{fig:dubins_compression}.

As shown in \cref{fig:dubins_compression}, the approximation requires $1.7$\,ms per step, against $2.6$\,ms for the exact MPC solved with PIQP \cite{Schwan2023} and $2.7$\,ms with warm-started Moreau \cite{moreau2026}.
Projecting $\theta$ onto $n_\eta=120$ of its $306$ dimensions reduces the memory from $7.9$\,GB to $3.2$\,GB and the time per step to $0.71$\,ms, with a median input error of $4.2\cdot 10^{-3}$, essentially unchanged from the uncompressed approximation ($4.0\cdot 10^{-3}$).
Adding the Galerkin projection (G2) further reduces the memory to $0.72$\,GB and the time per step to $0.44$\,ms, $6\times$ faster than PIQP, with a median input error of $4.4\cdot 10^{-3}$ and $3$ collisions, against $2$ for the exact MPC.
More aggressive projections reduce the memory down to $0.43$\,GB, but the input error grows, reaching $3.5\cdot 10^{-2}$ and $13$ collisions for $n_\eta=40$ (T4).

\section{Conclusions and Limitations}\label{section:conclusion}
We proposed a sample-efficient approximation scheme for parametric QPs, with a focus on explicit MPC.
The scheme combines two separate trajectory piecewise-linear approximations with a projection onto the non-negative orthant.
It can incorporate new training points on the fly without retraining, and, unlike many existing approaches, it is not restricted to QPs in which the parameters enter only the right-hand side of the constraints.
Compression can further be applied to reduce both the computational cost and the memory footprint of the scheme.
Our experiments show that, given the same amount of data, the proposed scheme outperforms neural-network-based alternatives.

A current limitation of our method lies in how the weights of the blended Taylor expansions in \cref{eq:approximation} are computed.
Evaluating the KKT residuals in \cref{eq:metric:kkt}, as well as performing the verification in \cref{eq:residual_approx}, requires access to the full primal-dual solution at each training point.
In explicit MPC, however, one is typically interested only in approximating the first optimal control input, not the full primal-dual solution.
Future work will address this limitation by developing a weight computation scheme that does not rely on the full primal-dual solution.

\bibliography{config/bibliography.bib}
\bibliographystyle{icml2026}

\appendix
\section{MPC Problems as Parametric QPs}\label{app:mpc}
In this appendix we explicitly formulate the problems in \cref{example:linear_mpc,example:rti} as QPs in the form given in \cref{eq:qp}.

\subsection{Linear MPC}\label{section:app:linear_mpc}

Consider the linear MPC problem~\cref{eq:linear_mpc} of \cref{example:linear_mpc}.
Let $G_x \in \R^{p_x \times n}$ and $G_u \in \R^{p_u \times m}$, and order the decision variable as
$x = (x_{0|t},\dots,x_{N|t},u_{0|t},\dots,u_{N-1|t}) \in \R^{n_x}$,
so that $n_x = (N+1)n + Nm$, $n_\text{eq} = (N+1)n$, and $n_\text{in} = N(p_x + p_u)$.
Expanding the cost of~\cref{eq:linear_mpc} and dropping the constant terms, which do not affect the optimizer, yields
\begin{subequations}\label{eq:linear_mpc_ingredients}
\begin{align}
P &= 2\operatorname{diag}\left(I_N \otimes Q,\, S,\, I_N \otimes R\right), \\
\q &= -2\left(\mathbf{1}_N \otimes Q x_\text{ref},\, S x_\text{ref},\, \mathbf{1}_N \otimes R u_\text{ref}\right),
\end{align}
where the factor $2$ compensates for the $\frac{1}{2}$ in~\cref{eq:qp}.
The initial condition and the dynamics are collected in
\begin{align*}
A &= \begin{bmatrix} e_1^\top \otimes I_n & 0 \\
  \begin{bmatrix} 0_{N\times 1} & I_N \end{bmatrix} \otimes I_n - \begin{bmatrix} I_N & 0_{N\times 1} \end{bmatrix} \otimes A & -I_N \otimes B \end{bmatrix}, \\
\b &= (x_t,\, 0_{Nn}),
\end{align*}
where $e_1 \in \R^{N+1}$ is the first canonical basis vector.
The first block row enforces $x_{0|t} = x_t$, and the second enforces $x_{k+1|t} - Ax_{k|t} - Bu_{k|t} = 0$ for $k \in [0,N-1]$.
Finally, the state constraints on $x_{1|t},\dots,x_{N|t}$ and the input constraints on $u_{0|t},\dots,u_{N-1|t}$ yield
\begin{align*}
G &= \operatorname{diag}\left(\begin{bmatrix} 0_{Np_x \times n} & I_N \otimes G_x \end{bmatrix},\, I_N \otimes G_u\right), \\
h &= \left(\mathbf{1}_N \otimes h_x,\, \mathbf{1}_N \otimes h_u\right).
\end{align*}
\end{subequations}
The matrices $P$, $A$, $G$ and the vector $h$ do not depend on $\theta = (x_t, x_\text{ref}, u_\text{ref})$, whereas $\q$ is linear in $(x_\text{ref}, u_\text{ref})$ and $\b$ is linear in $x_t$.

\subsection{Nonlinear MPC using RTI}\label{section:app:nonlinear_mpc}

In \cref{example:rti}, the cost is unchanged and the dynamics and constraints are replaced by their linearizations along the shifted previous prediction.
Hence, the decision variable, $P$, and $\q$ are as in \cref{eq:linear_mpc_ingredients}.
Let $g$ take values in $\R^p$, so that $n_\text{in} = Np$.
Collecting the Jacobians in the block-diagonal matrices
\begin{align*}
\bar A_t &= \operatorname{diag}(A_{0|t},\dots,A_{N-1|t}), ~ \bar B_t = \operatorname{diag}(B_{0|t},\dots,B_{N-1|t}), \\
\bar G^x_t &= \operatorname{diag}(G^x_{0|t},\dots,G^x_{N-1|t}),~ \bar G^u_t = \operatorname{diag}(G^u_{0|t},\dots,G^u_{N-1|t}),
\end{align*}
the remaining QP data are
\begin{align*}
\A &= \begin{bmatrix} e_1^\top \otimes I_n & 0 \\ \begin{bmatrix} 0_{N\times 1} & I_N \end{bmatrix} \otimes I_n - \begin{bmatrix} \bar A_t & 0 \end{bmatrix} & -\bar B_t \end{bmatrix}, \\
\b &= (x_t,\, c_{0|t},\dots,c_{N-1|t}), \\
G &= \begin{bmatrix} \bar G^x_t & 0_{Np\times n} & \bar G^u_t \end{bmatrix}, \\
h &= (h_{0|t},\dots,h_{N-1|t}).
\end{align*}
Compared with the linear case, the Kronecker products $I_N \otimes A$ and $I_N \otimes B$ are replaced by block-diagonal matrices containing the time-varying Jacobians, which depend on $\theta$ through the linearization point (similar to $c_{k|t}$ and $h_{k|t}$).




\balance

\end{document}